\documentclass[aps,prd,reprint,superscriptaddress,nofootinbib,longbibliography,floatfix]{revtex4-2}
\usepackage[T1]{fontenc}
\usepackage{lmodern}
\usepackage[utf8]{inputenc}
\usepackage{amsmath,amssymb,bm,mathrsfs}
\usepackage{graphicx,booktabs,array,tabularx}
\usepackage{xcolor,microtype}
\usepackage{placeins}
\usepackage[colorlinks=true,citecolor=blue!55!black,linkcolor=blue!55!black,urlcolor=blue!55!black]{hyperref}
\graphicspath{{figures/}}
\newcommand{\dd}{\mathop{}\!\mathrm{d}}
\newcommand{\sgn}{\operatorname{sgn}}
\begin{document}
\title{Thermodynamic topological phase transition in two-charge STU--AdS black holes: the $\overline{W}^{0-\leftrightarrow1+}$ subclass}

\author{Dejiang Yin}
\email{yyin.dejiang@gmail.com}
\affiliation{College of Physics, Guizhou University, Guiyang 550025, People’s Republic of China}
   
\author{Qi-Qi Liang}
\affiliation{College of Physics, Guizhou University, Guiyang 550025, People’s Republic of China}
   
\author{Yu-Die Wan}
\affiliation{College of Physics, Guizhou University, Guiyang 550025, People’s Republic of China}
   
\author{Li-yun Zhang}
\email{liy\_zhang@hotmail.com}
\affiliation{College of Physics, Guizhou University, Guiyang 550025, People’s Republic of China}

\date{\today}

\begin{abstract}
From a thermodynamic topological perspective, we investigate four dimensional two-charge AdS black holes in STU gauged supergravity in the canonical ensemble
, constructing the thermodynamic vector field from the generalized off-shell free energy and characterizing its zeros within Duan's $\phi$-mapping topological current theory.
We identify four representative thermodynamic defect structures: one realizes the established $W^{0-\leftrightarrow1+}$ class, two realize the established $\overline W^{1+}$ subclass, and the fourth defect structure reveals a new thermodynamic topological subclass corresponding to the recently conjectured $\overline W^{0-\leftrightarrow1+}$ subclass. The fourth defect profile has locally stable innermost and outermost branches and contains one generation point (GP) and one annihilation point (AP). As the auxiliary inverse temperature increases, the GP generates an additional stable--unstable pair. The stable innermost zero then reaches the lower horizon-radius boundary and leaves the physical domain of branch structure, producing a thermodynamic topological phase transition from $W=+1$ to $W=0$ while an unstable--stable pair remains. The number of finite equilibrium states consequently changes from 1 to 3 and then to 2. The remaining pair annihilates at the AP, after which no finite equilibrium state exists. 
Our results provide a black hole realization of the conjectured thermodynamic topological subclass, extending the range of thermodynamic topological structures and demonstrating the effect of charge asymmetry on equilibrium branch evolution and boundary-induced thermodynamic topological phase transitions. They further emphasize that inverse Hawking temperature asymptotics alone do not uniquely determine the thermodynamic topological subclass, which also depends on the internal defect-branch structure and the global topological number.
\end{abstract}

\maketitle

\section{Introduction}
\label{sec:intro}

Black hole thermodynamics establishes a correspondence between black hole mechanics and ordinary thermodynamics through the temperature and entropy assigned to event horizons
\cite{1973PhRvD...7.2333B,1975CMaPh..43..199H,1973CMaPh..31..161B}.
The gravitational action and thermodynamic ensemble determine the free energy and equilibrium states, while entropy is given by the horizon area in Einstein gravity and, more generally, by the Noether charge
\cite{1977PhRvD..15.2752G,1986PhRvD..33.2092Y,1990PhRvD..42.3376B,1993PhRvD..48.3427W,1994PhRvD..50..846I}.
Anti-de Sitter (AdS) black holes exhibit the Hawking--Page and small--large black hole phase transitions
\cite{1982CMaPh..87..577H,1999PhRvD..60f4018C,1999PhRvD..60j4026C}.
Treating the cosmological constant as thermodynamic pressure
extends the framework of black hole thermodynamics to
encompass criticality, reentrant phase transitions, triple
points, and multicritical behavior~\cite{2009CQGra..26s5011K,2011CQGra..28w5017D,2011CQGra..28l5020D,2015CaJPh..93..999K,2017CQGra..34f3001K,2012JHEP...07..033K,2012JHEP...11..110G,2013PhRvD..88j1502A,2014CQGra..31d2001A,2014JHEP...09..080F,2022JHEP...12..117T}.

Wei \textit{et} al. introduced thermodynamic topology, in which black hole equilibrium states are interpreted as topological defects in thermodynamic parameter space
\cite{2022PhRvL.129s1101W}.
The generalized off-shell free energy provides the basis for constructing a thermodynamic vector field, with its zero points corresponding to equilibrium states. At these points, the auxiliary inverse temperature coincides with the inverse Hawking temperature.
Duan's $\phi$-mapping topological current theory assigns a local winding number $w_i$ to each isolated zero
\cite{1998NuPhB.514..705D}.
The sign of $w_i$ distinguishes locally stable ($w_i=+1$) from unstable ($w_i=-1$) black hole branches, while summing the winding numbers of all isolated zeros gives the global topological number, $W=\sum_i w_i$.
The initial classification consisted of three classes, distinguished by $W=-1$, $0$, and $+1$
\cite{2022PhRvL.129s1101W}.
Related topological approaches have also been developed to investigate critical points, Davies points, and Hawking--Page phase transitions
\cite{2022PhRvD.105j4003W,2022PhRvD.105j4053Y,2022PhRvD.106f4059Y,2024JHEP...03..138Y,2025JHEAp..45...87H,2023PhRvD.107j6009G}.

The initial three-class scheme was refined by incorporating the asymptotic behavior of the inverse Hawking temperature at the lower- and large-radius endpoints, leading to four universal classes: $W^{1-}$, $W^{0+}$, $W^{0-}$, and $W^{1+}$~\cite{2024PhRvD.110h1501W}. The resulting classes also distinguish the stability patterns of the innermost and outermost black hole branches. The classification was subsequently extended to include the temperature-dependent $W^{0-\leftrightarrow1+}$ class, together with the $\overline W^{1+}$ and $\widehat W^{1+}$ subclasses within the $W^{1+}$ sector~\cite{2025PhRvD.111f1501W}. An extended framework was also developed by unifying three complementary topological approaches to characterize black hole phases, spinodal curves, and critical points~\cite{2025EPJC...85.1372W}. 
Further subclasses have been identified in different
gravitational theories, including $\widetilde W^{1+}$
in higher odd-dimensional, multiply rotating Kerr--AdS
black holes, $\ddot W^{1-}$ in charged static
Ho\v{r}ava--Lifshitz black holes, and
$\overline W^{0-}$ in five-dimensional four-charge
AdS black holes in $STU-W^2U$ gauged supergravity
\cite{2025PhRvD.112l4024A,2025EPJC...85.1386C,
2026EPJC...86..187W}.
A recent review summarizes the development of thermodynamic topology and the identified and conjectured topological classes and subclasses~\cite{2026SCPMA..6960401W}.
Accordingly, thermodynamic topological classes and subclasses are distinguished by the joint consideration of the global topological number $W$, the winding sequence $\{w_i\}$ ordered by increasing horizon radius, the inverse-temperature endpoint limits $\beta(r_m)$ and $\beta(\infty)$, and the evolution of defect branches with $\tau$, including the relative ordering of interior generation
and annihilation events with respect to boundary crossings~\cite{2024PhRvD.110h1501W,2025PhRvD.111f1501W,2025PhRvD.112l4024A,2026SCPMA..6960401W,2026arXiv260707364W,2026arXiv261041585Y}.

Beyond these developments in classification,
thermodynamic topology has been applied to black
holes in a wide range of gravitational theories.
Applications include rotating and accelerating black holes, as well as Lorentzian NUT-charged spacetimes
\cite{2023PhRvD.107b4024W,2023PhRvD.107h4002W,2023PhRvD.108h4041W,2023EPJC...83..365W,2024PhLB..85638919Z,2025PhLB..86039163Z}, higher-curvature and modified gravity solutions, including static black holes in conformal Killing gravity
\cite{2023PhRvD.107f4015B,2023PhRvD.107f4023L,2024PTEP.2024d3E01H,2025PhRvD.111f4006J,2024ChPhC..48i5101W,2023EPJC...83..872C,2025EPJC...85..828C}, nonlinear electromagnetic and dilatonic black holes
\cite{2022PhLB..83537591Y,2023EPJC...83..773Z,2023PDU....4201361A,2024EPJC...84.1204H,2026EPJC...86...78B}, and lower-dimensional solutions
\cite{2024PhRvD.110b4054W,2025PhLB..86539482C}.
Other studies have examined black hole
thermodynamics with Rényi statistics
~\cite{2024JHEAp..42...63B},
the ensemble dependence of phantom AdS black holes
in massive gravity
~\cite{2024PDU....4601617C},
and bulk--boundary thermodynamic equivalence
~\cite{2023JHEP...06..115Z}.
For the four-dimensional dyonic AdS black hole
with quasitopological electromagnetism,
Ref.~\cite{2024EPJC...84.1294C} identified a
multiple defect curve structure, which was
subsequently classified as a realization of the
$\widehat W^{1+}$ subclass in
Ref.~\cite{2025PhRvD.111f1501W}.

Recent studies have further refined the classification
by identifying subclasses with distinct inverse-
temperature endpoint behavior and internal
defect-branch structures.
The charged McGuigan--Nappi--Yost black hole realizes
the $\breve W^{1+}$ subclass, characterized by a
divergent inverse temperature at the minimal horizon
radius and a finite positive large-horizon limit
\cite{2026arXiv261041585Y}.
The magnetic GMGHS black hole realizes the
$\overline W^{1-}$ subclass, while an additional
AdS realization has been reported for slowly rotating,
magnetically charged Kerr black holes in nonlinear
electrodynamics~\cite{Yin:2026fig,2026arXiv260916568Z}.
A further subclass, $\widetilde W^{0-}$, has been
identified in regular Bardeen--AdS black holes
\cite{Wan:2026cpm}.
These examples demonstrate that distinct
thermodynamic topological subclasses can arise from
different endpoint asymptotics as well as different
internal defect-branch structures, including cases
with identical endpoint limits.
The causal magnetic nonlinear-electrodynamics
solution studied in Ref.~\cite{2026arXiv261036796L}
realizes the $\overline W^{0+\leftrightarrow1-}$
subclass and motivates the investigation of a
complementary branch structure,
$\overline W^{0-\leftrightarrow1+}$.
For a summary of the identified and conjectured thermodynamic topological (sub)classes, 
including their inverse-temperature asymptotic behaviors and defect-branch structures, see Refs.~\cite{2026arXiv261041585Y,Yin:2026fig}.

Four dimensional charged AdS black holes in STU
gauged supergravity provide a setting for examining
these structures~\cite{1999NuPhB.554..237D,
1999NuPhB.558...96C}.
Their thermodynamic properties and canonical phase
structures have been extensively studied
\cite{1999JHEP...04..024C,2011PhRvD..84b4037C,
2015JHEP...09..184C}.
The thermodynamic topology of static multi-charge
AdS black holes in gauged supergravity was investigated
by Wu \textit{et al.}, with the four-dimensional
static two-charge AdS Horowitz--Sen (HS) solution
providing one of the early examples in which a
temperature-dependent thermodynamic topological
phase transition was identified
\cite{2024JHEP...06..213W}.
Wu \textit{et al.} subsequently identified the
four-dimensional static two-charge STU--AdS black
hole as a realization of the
$W^{0-\leftrightarrow1+}$ class and the
$\overline W^{1+}$ subclass in different ranges of
the charge parameters
\cite{2025PhRvD.111f1501W}.
More recently, boundary-induced changes in the
global topological number along fixed physical charge
families have been examined for several representative
black hole solutions, including the four-dimensional
Horowitz--Sen sector
\cite{2026arXiv260707364W}.
Building on these studies, we systematically
investigate the dependence of defect-branch evolution
on charge asymmetry in the four-dimensional
two-charge STU--AdS family, working in the canonical
ensemble at fixed physical charges and pressure.
Along a fixed-charge family, the solution parameters
$q_i$ vary with the mass parameter $m$, as follows
from
$Q_i=\frac{1}{2}\sqrt{q_i(q_i+2m)}$.
This dependence is retained in constructing the
thermodynamic quantities and the defect curve.
At fixed charge product and pressure, varying
$Q_1/Q_2$ changes the existence and locations of
turning points and the associated generation and
annihilation points, while leaving the endpoint limits
$\beta(r_h\to0^+)$ and $\beta(r_h\to\infty)$ unchanged.
The analysis reveals additional thermodynamic defect
structures and establishes a physical realization
of the $\overline W^{0-\leftrightarrow1+}$ subclass.
By identifying distinct defect-branch configurations across the investigated charge-asymmetry range and determining the ordering of interior generation and annihilation events relative to lower-boundary crossings, this study clarifies the mechanisms governing the temperature-dependent thermodynamic topological phase transition in this early realization and provides further physical examples of defect-branch evolution for the development of thermodynamic topological classification.

Here we apply the generalized off-shell free energy and Duan's $\phi$-mapping topological current theory to the fixed-charge two-charge STU--AdS family. 
The paper is organized as follows. Section~\ref{sec:solution} presents the STU--AdS solution and its thermodynamic quantities. Section~\ref{sec:boundary} constructs the generalized off-shell free energy and thermodynamic vector field and derives the local winding numbers and global topological number. Section~\ref{sec:profiles} maps the parameter space and analyzes the four representative defect-curve profiles. Section~\ref{sec:realization} examines the vector-field configurations, winding numbers, and boundary-induced thermodynamic topological phase transition. Section~\ref{sec:discussion} compares the results with previous classifications, and Sec.~\ref{sec:conclusions} summarizes the findings.

\section{Four-dimensional two-charge STU--AdS black hole}
\label{sec:solution}

The four-dimensional static four-charge AdS solution in STU gauged supergravity, restricted to the two-charge sector $q_1,q_2>0$ and $q_3=q_4=0$, is described by the metric~\cite{1999NuPhB.554..237D,2011PhRvD..84b4037C,2011CQGra..28q5004C,2024JHEP...06..213W}
\begin{equation}
\dd s^2=-\mathcal H^{-1/2}f\,\dd t^2+
\mathcal H^{1/2}\left(f^{-1}\dd r^2+r^2\dd\Omega_2^2\right),
\label{eq:metric}
\end{equation}
where
\begin{equation}
\begin{aligned}
\mathcal H&=H_1H_2,\qquad H_i=1+\frac{q_i}{r},\\
f&=1-\frac{2m}{r}+\frac{(r+q_1)(r+q_2)}{l^2}.
\end{aligned}
\label{eq:metric-functions}
\end{equation}
Here $m$ is the mass parameter, $q_1,q_2>0$ are the electric charge parameters, and $l$ is the AdS radius.
The gauge potentials and scalar fields are also given by
\cite{2025PhRvD.111f1501W}
\begin{equation}
A^i=\frac{\sqrt{q_i(q_i+2m)}}{2(r+q_i)}\,\dd t,
\qquad X_i=H_i^{-1}\mathcal H^{1/4},
\label{eq:matter}
\end{equation}
where $i=1,2$ for the nonvanishing gauge potentials, with $A^3=A^4=0$, while the scalar fields are defined for $i=1,\ldots,4$, with $H_3=H_4=1$.
In units $G=c=\hbar=k_{\rm B}=1$, the mass, physical electric charges, entropy, and Hawking temperature are
\cite{2011PhRvD..84b4037C,2025PhRvD.111f1501W}
\begin{align}
M&=m+\frac{q_1+q_2}{4},\qquad
Q_i=\frac12\sqrt{q_i(q_i+2m)},
\label{eq:mass-charge}\\
S&=\pi r_h\sqrt{(r_h+q_1)(r_h+q_2)},\label{eq:entropy}\\
T&=\frac{l^2+3r_h^2+2r_h(q_1+q_2)+q_1q_2}
{4\pi l^2\sqrt{(r_h+q_1)(r_h+q_2)}}.
\label{eq:temperature}
\end{align}
The electric potentials, pressure, and thermodynamic volume read
\begin{equation}
\begin{aligned}
\Phi_i&=\frac{Q_i}{r_h+q_i},\qquad P=\frac{3}{8\pi l^2},\\
V&=\frac{\pi r_h}{3}\left[4r_h^2+3r_h(q_1+q_2)+2q_1q_2\right].
\end{aligned}
\label{eq:potentials}
\end{equation}
These quantities satisfy the first law
\begin{equation}
\dd M=T\,\dd S+\sum_{i=1}^2\Phi_i\,\dd Q_i+V\,\dd P.
\label{eq:firstlaw}
\end{equation}

We consider the canonical ensemble at fixed $Q_1,Q_2$ and $P$.
Equation~\eqref{eq:mass-charge} then gives
\begin{equation}
q_i(m)=\sqrt{m^2+4Q_i^2}-m.
\label{eq:fixedQ}
\end{equation}
The horizon condition $f(r_h)=0$ is equivalent to
\begin{equation}
\begin{aligned}
m&=\frac{r_h}{2}\left[1+\frac{(r_h+q_1)(r_h+q_2)}{l^2}\right],\\
0&=r_h^3+(q_1+q_2)r_h^2+(q_1q_2+l^2)r_h-2ml^2.
\end{aligned}
\label{eq:horizon}
\end{equation}
For each fixed solution, the radial derivative of the metric function is
$f'(r)=\frac{2m}{r^2}+\frac{2r+q_1+q_2}{l^2}>0$.
Moreover, $f(r)$ increases from $-\infty$ to $+\infty$ as $r$ runs from $0^+$ to $\infty$.
There is therefore exactly one positive root, corresponding to the event horizon, and the physical domain is $r_h\in(0,\infty)$.
The lower endpoint is $r_m=0$, approached as $m\to0^+$, for which $r_h\to0^+$ and $S\to0$.
This zero-area limit lies outside the domain of black hole equilibrium states.

Subscripts $m$ denote total derivatives with respect
to the mass parameter $m$ along the
fixed-$(Q_1,Q_2,l)$ family, including the induced
dependence of $q_i$ and $r_h$ on $m$.
For example, $T_m=\mathrm{d}T/\mathrm{d}m$ and
$T_{mm}=\mathrm{d}^2T/\mathrm{d}m^2$.
Using $q_{i,m}=-q_i/(m+q_i)$, differentiation of Eq.~\eqref{eq:horizon} yields
\begin{equation}
r_{h,m}=
\frac{2l^2+r_h\left[\frac{q_1(r_h+q_2)}{m+q_1}
+\frac{q_2(r_h+q_1)}{m+q_2}\right]}
{l^2+3r_h^2+2r_h(q_1+q_2)+q_1q_2}>0.
\label{eq:rder}
\end{equation}
Moreover,
\begin{equation}
M_m=1-\frac{q_1}{4(m+q_1)}-\frac{q_2}{4(m+q_2)}>\frac12.
\label{eq:Mder}
\end{equation}
Along the fixed-$Q_1,Q_2,P$ family, the first law reduces to $M_m=TS_m$, implying $S_m>0$ and $S_{r_h}>0$.
As $m\to\infty$, the charge parameters $q_i$ vanish and the horizon equation gives $r_h\to\infty$. Thus, $m$ parametrizes the canonical family monotonically over the full horizon-radius domain $r_h\in(0,\infty)$.

\section{Thermodynamic topology method}
\label{sec:boundary}

\subsection{Generalized off-shell free energy and vector field}

To identify equilibrium black holes as thermodynamic defects, we introduce the generalized off-shell free energy~\cite{2022PhRvL.129s1101W,2024JHEP...06..213W}
\begin{equation}
\mathcal F=M-\frac{S}{\tau},
\label{eq:off}
\end{equation}
Here $\tau>0$ is an auxiliary inverse temperature,
independent of $r_h$.
On shell, $\tau=\beta=1/T$, and $\mathcal F$ reduces to
$M-TS$, canonical free energy
at fixed $Q_1,Q_2,P$, with $M$ interpreted as enthalpy
\cite{2017CQGra..34f3001K,2011PhRvD..84b4037C}.
Substituting Eqs.~\eqref{eq:mass-charge}--\eqref{eq:entropy} and the horizon condition gives
\begin{equation}
\begin{aligned}
\mathcal F={}&\frac{r_h}{2}\left[1+\frac{(r_h+q_1)(r_h+q_2)}{l^2}\right]
+\frac{q_1+q_2}{4}\\
&-\frac{\pi r_h}{\tau}\sqrt{(r_h+q_1)(r_h+q_2)}.
\end{aligned}
\label{eq:off-explicit}
\end{equation}
Equations~\eqref{eq:fixedQ} and \eqref{eq:horizon} determine $m$ and $q_i$ as functions of $r_h$. Accordingly, $\partial_{r_h}\mathcal F$ is evaluated at fixed $\tau,Q_1,Q_2,P$, including the induced dependence of $m$ and $q_i$ on $r_h$.

We represent the stationary points of $\mathcal F$ as zero points of a two-component thermodynamic vector field by introducing the auxiliary variable $\Theta\in(0,\pi)$
\cite{2022PhRvL.129s1101W,2025PhRvD.111f1501W,2026PhLB..87940658T}
\begin{equation}
\boldsymbol\phi=\left(\phi^{r_h},\phi^\Theta\right)
=\left(\frac{\partial\mathcal F}{\partial r_h},
-\frac{\cos\Theta}{\sin^2\Theta}\right).
\label{eq:phi-definition}
\end{equation}
Along this fixed-$Q_1,Q_2,P$ family, the first law gives
\begin{equation}
\phi^{r_h}=S_{r_h}\left(T-\frac1\tau\right)
=\frac{M_m}{r_{h,m}}\left(1-\frac{\beta}{\tau}\right).
\label{eq:phi-firstlaw}
\end{equation}
The explicit radial component is
\begin{equation}
\begin{aligned}
\phi^{r_h}={}&\left[1-\frac{q_1}{4(m+q_1)}-\frac{q_2}{4(m+q_2)}\right]\\
&\times\left\{2l^2+r_h\left[\frac{q_1(r_h+q_2)}{m+q_1}
+\frac{q_2(r_h+q_1)}{m+q_2}\right]\right\}^{-1}\\
&\times\biggl[l^2+3r_h^2+2r_h(q_1+q_2)+q_1q_2\\
&\hspace{1.8em}-\frac{4\pi l^2}{\tau}\sqrt{(r_h+q_1)(r_h+q_2)}\biggr].
\end{aligned}
\label{eq:phi}
\end{equation}
Since $\phi^\Theta=0$ only at $\Theta=\pi/2$, the zero points satisfy
\begin{equation}
\tau=\beta(r_h)=
\frac{4\pi l^2\sqrt{(r_h+q_1)(r_h+q_2)}}
{l^2+3r_h^2+2r_h(q_1+q_2)+q_1q_2}.
\label{eq:defect}
\end{equation}
Equations~\eqref{eq:fixedQ}, \eqref{eq:horizon}, and \eqref{eq:defect} define the defect curve $(\tau,r_h)=(\beta(m),r_h(m))$.
Each intersection of the defect curve with a fixed-$\tau$ line represents a black hole equilibrium state.

The normalized field $n^a=\phi^a/|\boldsymbol\phi|$, with $a=1,2$, defines Duan's topological current
\cite{1998NuPhB.514..705D,2022PhRvL.129s1101W,2026SCPMA..6960401W}
\begin{equation}
j^\mu=\frac{\epsilon^{\mu\nu\rho}\epsilon_{ab}}{2\pi}
\partial_\nu n^a\partial_\rho n^b
=\delta^{(2)}(\boldsymbol\phi)J^\mu(\phi/x),
\label{eq:current}
\end{equation}
where $x^\mu=(\tau,r_h,\Theta)$ and
\begin{equation}
J^\mu(\phi/x)=
\frac12\epsilon^{\mu\nu\rho}\epsilon_{ab}
\partial_\nu\phi^a\partial_\rho\phi^b.
\end{equation}
We adopt the orientation $\epsilon^{\tau r_h\Theta}=+1$ and $\epsilon_{12}=+1$.
For a fixed-$\tau$ spatial section $\Sigma_\tau$ of the physical domain
$\mathcal D=(0,\infty)\times(0,\pi)$, the global topological number is
\begin{equation}
W=\int_{\Sigma_\tau}j^\tau\,\dd r_h\,\dd\Theta
=\sum_i\beta_i\eta_i=\sum_iw_i.
\label{eq:winding}
\end{equation}
Here $\beta_i$ and $\eta_i$ denote the Hopf index and Brouwer degree of the $i$th zero point, respectively, while $w_i$ is its winding number. The Hopf index $\beta_i$ is distinct from the inverse Hawking temperature $\beta$. The sum includes only isolated zero points in the interior of the physical domain. At a simple zero, $\beta_i=1$ and $\eta_i=\sgn J^\tau$, since $\partial_\Theta\phi^\Theta|_{\pi/2}=1$.

At a simple zero, the Jacobian is
\begin{equation}
\begin{aligned}
J^\tau&=\det\frac{\partial(\phi^{r_h},\phi^\Theta)}
{\partial(r_h,\Theta)}
=S_{r_h}T_{r_h},\\
w_i&=\sgn J^\tau=-\sgn\beta_{r_h}.
\end{aligned}
\label{eq:Jacobian}
\end{equation}
Here the radial derivatives are evaluated at fixed $Q_1,Q_2,P$.
At a zero point, the radial curvature of the off-shell free energy is
$\left.\frac{\partial^2\mathcal F}{\partial r_h^2}\right|_{\rm zero}
=S_{r_h}T_{r_h}=J^\tau$.
A locally stable state has $w=+1$ and corresponds to a radial local minimum of $\mathcal F$, whereas a locally unstable state has $w=-1$ and corresponds to a radial local maximum. Throughout, stability refers to this local canonical criterion.

The degenerate points (DPs) satisfy
$\phi^{r_h}=\phi^\Theta=0,\qquad
J^\tau=0,$ or, equivalently, $\partial_{r_h}\phi^{r_h}=0$ and $\beta_{r_h}=0$ on the defect curve.
An interior local minimum of $\beta(r_h)$ defines a generation point (GP), at which a pair of zero points with opposite winding numbers is created as $\tau$ increases. Conversely, an interior local maximum defines an annihilation point (AP), at which the pair disappears. Since the two zero points carry opposite winding numbers, neither process changes the global topological number $W$~\cite{2024PhRvD.110h1501W,2025PhRvD.111f1501W}.

\subsection{Asymptotic behavior and global topological number}

Thermodynamic topological classification combines the global topological number, the winding sequence along increasing horizon radius, the stability of the innermost and outermost branches, and the limiting behavior of the inverse Hawking temperature. We evaluate the inverse Hawking temperature in the two limiting regimes of the physical horizon-radius domain: $r_h\to r_m=0$ and $r_h\to\infty$.
Its charge dependence can be expressed in terms of the dimensionless combination
$\alpha=4Q_1Q_2/l^2$.
For fixed $Q_1,Q_2,l$, the corresponding limits follow from Eq.~\eqref{eq:defect}:
\begin{align}
\beta_m\equiv\lim_{r_h\to0^+}\beta(r_h)
&=\frac{8\pi\sqrt{Q_1Q_2}}{1+\alpha},
\label{eq:betam}
\end{align}
\begin{align}
\beta(r_h)&=\frac{4\pi l^2}{3r_h}
\left[1-\frac{l^2}{3r_h^2}+O(r_h^{-4})\right]
\to0^+, r_h\to\infty.
\label{eq:large}
\end{align}
In the small-horizon limit, the derivative controlling the stability of the innermost branch is
\begin{equation}
\left.\frac{T_{r_h}}{T}\right|_{r_h\to0^+}
=\frac{(Q_1+Q_2)(-\alpha^2+6\alpha-1)}
{8Q_1Q_2(1+\alpha)}.
\label{eq:slope}
\end{equation}
The innermost branch is locally stable for
$3-2\sqrt2<\alpha<3+2\sqrt2$
and locally unstable for
$0<\alpha<3-2\sqrt2$ or $\alpha>3+2\sqrt2$.
At the two critical values, the leading small-horizon derivative vanishes, and higher-order terms are required to determine the stability.
The outermost large-black hole branch is locally stable for all positive charges.

The asymptotic directions of the thermodynamic vector field determine the global topological number
\cite{2024PhRvD.110h1501W,2026SCPMA..6960401W,2026arXiv260707364W}.
For the physical parameter space
$\Sigma=(0,\infty)\times(0,\pi)$, Eq.~\eqref{eq:phi} gives
\begin{align}
\phi^{r_h}(0^+)&=\frac{1+\alpha}{4}
\left(1-\frac{\beta_m}{\tau}\right),
\label{eq:phileft}\\
\phi^{r_h}(r_h)&=\frac{3r_h^2}{2l^2}
-\frac{2\pi r_h}{\tau}
+\frac12+O(r_h^{-2}),
\qquad r_h\to\infty.
\label{eq:phiright}
\end{align}
At sufficiently large $r_h$, $\phi^{r_h}>0$, while $\phi^\Theta$ points downward as $\Theta\to0^+$ and upward as $\Theta\to\pi^-$.

We evaluate the degree using the boundary construction of Refs.~\cite{2024PhRvD.110h1501W,2026SCPMA..6960401W} on a finite rectangular region
$
\Sigma_{\epsilon,R,\delta}
=[\epsilon,R]\times[\delta,\pi-\delta],
$
and subsequently take $\epsilon\to0^+$, $R\to\infty$, and $\delta\to0^+$.
The right, upper, left, and lower segments, denoted by $I_1,I_2,I_3,I_4$, are traversed upward, leftward, downward, and rightward, respectively, giving a counterclockwise orientation.
The normalized field tends to $(0,+1)$ on the upper boundary and $(0,-1)$ on the lower boundary.
On the equatorial line $\Theta=\pi/2$, the radial component points outward at the large-radius boundary. At the lower-radius boundary, its direction changes sign at $\tau=\beta_m$ according to Eq.~\eqref{eq:phileft}.
This reversal corresponds to a zero point reaching the zero-area limit, where the associated equilibrium branch meets the boundary of the physical domain.

Taking the radial and angular limits of this counterclockwise contour gives
\begin{equation}
W=\lim_{\substack{\epsilon\to0^+,\ R\to\infty\\
\delta\to0^+}}
\frac1{2\pi}\oint_{\partial\Sigma_{\epsilon,R,\delta}}
\epsilon_{ab}n^a\,\dd n^b.
\label{eq:boundary-integral}
\end{equation}
The resulting topological number is
\begin{equation}
\begin{aligned}
W&=\frac{\sgn\phi^{r_h}(\infty)
-\sgn\phi^{r_h}(0^+)}{2}\\
&=\frac{1-\sgn(\tau-\beta_m)}{2},
\qquad \tau\ne\beta_m.
\end{aligned}
\label{eq:degree}
\end{equation}
Equation~\eqref{eq:degree} gives $W=+1$ for $0<\tau<\beta_m$ and $W=0$ for $\tau>\beta_m$.

At $\tau=\beta_m$, the limiting zero lies on the excluded boundary, where the normalized vector field is undefined. We determine $W$ on this critical slice by summing the winding numbers of the interior zero points. The one-sided limits give the transition $W:+1\longrightarrow0$.
Away from the two critical charge values, the small-horizon stability determines whether this boundary crossing removes a zero point with $w=+1$ from the physical domain or admits a zero point with $w=-1$ as $\tau$ increases. Generation or annihilation of an interior pair with opposite winding numbers at finite radius leaves $W$ unchanged.

\subsection{Residue method}

The residue method of Ref.~\cite{2023JHEP...01..102F} provides an independent way to calculate the winding numbers of nondegenerate equilibrium states. Its equivalence to the $\phi$-mapping prescription under the condition $M''S'-S''M'\neq0$ was established in Ref.~\cite{2026PhLB..87940589S}. Along the fixed-$Q_1,Q_2,P$ family, primes denote derivatives with respect to $r_h$. The first law gives $M'=TS'$, and hence $M''S'-S''M'=T'(S')^2$.
Since $S'>0$, this condition holds at every nondegenerate point,
where $T'\neq0$, and fails at a degenerate point.
At a fixed auxiliary inverse temperature $\tau$, the equilibrium condition is $\tau=\beta(r_h)$.
Introducing a complex variable $z$, we define
the residue function
$\mathcal R(z)=1/[\tau-\beta(z)]$.
The analytic continuation is taken along the
fixed-$(Q_1,Q_2,P)$ family, including the induced
dependence of $m$ and $q_i$ on $r_h$.

At a nondegenerate equilibrium $z_i=r_{h,i}$, for which $\beta_{r_h}(r_{h,i})\neq0$, the function $\mathcal R(z)$ has a simple pole.
The residue theorem gives
\begin{equation}
\begin{aligned}
\operatorname{Res}_{z_i}\mathcal R
&=\frac1{2\pi i}\oint_{\gamma_i}\mathcal R(z)\,\dd z\\
&=-\frac1{\beta_{r_h}(r_{h,i})}
=\frac{T(r_{h,i})^2}{T_{r_h}(r_{h,i})},
\end{aligned}
\label{eq:residue}
\end{equation}
where $\gamma_i$ is a positively oriented contour enclosing the pole.
The last equality follows from $\beta=1/T$.

The local winding number and global topological number are therefore
\begin{equation}
w_i=\frac{\operatorname{Res}_{z_i}\mathcal R}
{|\operatorname{Res}_{z_i}\mathcal R|},
\qquad
W=\sum_i w_i.
\label{eq:residue-w}
\end{equation}
The sum runs over all real simple poles with
$r_{h,i}\in(0,\infty)$, corresponding to finite equilibrium states in the physical domain.

At an equilibrium state, the Jacobian in Eq.~\eqref{eq:Jacobian} is
$J^\tau=S_{r_h}T_{r_h}$.
Since $S_{r_h}>0$ and $T^2>0$, Eq.~\eqref{eq:residue} implies
$w_i =\operatorname{sgn}(T_{r_h}) =\operatorname{sgn}(S_{r_h}T_{r_h}) =\operatorname{sgn}J^\tau.$
The residue method reproduces the winding numbers obtained from Duan's $\phi$-mapping approach at every nondegenerate equilibrium state.

\subsection{Deflection angle and winding numbers}

The winding number measures the net rotation of the thermodynamic vector field around a zero point.
To calculate it, we use the unit vector field
\begin{equation}
\boldsymbol n(r_h,\Theta)=
\frac{(\phi^{r_h},\phi^\Theta)}
{\sqrt{(\phi^{r_h})^2+(\phi^\Theta)^2}},
\label{eq:unit-field}
\end{equation}
constructed from Eqs.~\eqref{eq:phi-definition} and \eqref{eq:phi}.

A closed contour enclosing the $i$th zero point can be parametrized as~\cite{2022PhRvD.105j4003W,2024EPJC...84.1294C}
\begin{equation}
\begin{aligned}
r_h(\vartheta)/r_0
&=r_{h,i}/r_0+\epsilon_{r,i}\cos\vartheta,\\
\Theta(\vartheta)
&=\frac{\pi}{2}+\epsilon_{\Theta,i}\sin\vartheta,
\qquad 0\leq\vartheta\leq2\pi.
\end{aligned}
\label{eq:contour}
\end{equation}
The fixed reference length $r_0>0$ makes the radial coordinate dimensionless.
The positive amplitudes satisfy
$0<\epsilon_{r,i}<\frac{r_{h,i}}{r_0}, \qquad 0<\epsilon_{\Theta,i}<\frac{\pi}{2},$
so that the entire contour lies within the physical domain $r_h>0$, $0<\Theta<\pi$.
The contour $C_i$ starts at its rightmost point and is traversed counterclockwise.
We choose the amplitudes so that the contour encloses only $ZP_i$ and does not intersect any other zero of $\boldsymbol\phi$.

The accumulated deflection of $\boldsymbol n$ along $C_i$ is
\begin{equation}
\begin{aligned}
\Omega_i(\vartheta)
&=\int_0^\vartheta
\epsilon_{ab}n^a
\frac{\dd n^b}{\dd\vartheta'}\,\dd\vartheta',\\
w_i&=\frac{\Omega_i(2\pi)}{2\pi},
\qquad \Omega_i(0)=0,
\end{aligned}
\label{eq:angle}
\end{equation}
Here $n^a$ is evaluated along the contour $C_i$.
The winding number is invariant under contour deformations
that do not cross another zero point.
For a nondegenerate zero, the local linearization gives the contour winding $w_i=\sgn J_i$, with $J_i=S_{r_h}T_{r_h}$.

\section{Thermodynamic topological classification}
\label{sec:profiles}
\subsection{Parameter space}

The interior defect structure depends on the charge parameters. We therefore map how these parameters shape the defect curves and the auxiliary inverse-temperature intervals over which black hole branches coexist. We introduce a fixed reference length $r_0$, set $l/r_0=1$ (so that $Pr_0^2=3/(8\pi)$), and plot the curves in the dimensionless coordinates $\tau/r_0$ and $r_h/r_0$. The focused parameter scan covers $0.25\leq Q_1/r_0\leq6$ and $0.155\leq\alpha\leq0.210$, with $Q_2=\alpha l^2/(4Q_1)$.

We also scan a wider range of charge magnitudes and asymmetries using $\chi=Q_1/Q_2\geq1$. By symmetry under interchange of the two charges, it is sufficient to consider $\chi\geq1$. The physical charges are then
$\frac{Q_1}{l}=\frac{\sqrt{\alpha\chi}}{2}, \qquad \frac{Q_2}{l}=\frac{\sqrt{\alpha/\chi}}{2}$.
The extended survey covers $10^{-8}\leq\alpha\leq10^8$ and $1\leq\chi\leq10^{12}$.
No additional defect-curve profiles beyond Types I--IV were found within the scanned parameter ranges.

\begin{figure}[t]
\centering
\includegraphics[width=\linewidth]{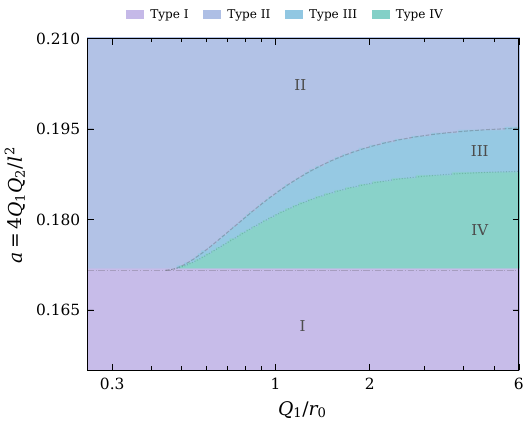}
\caption{Parameter-space regions of the four representative
profiles at $l/r_0=1$. The horizontal axis is the logarithmic
coordinate $Q_1/r_0$, and the vertical axis is $\alpha$.
The horizontal boundary corresponds to
$\alpha=\alpha_-=3-2\sqrt2$.
The upper and lower curved boundaries are determined by
Eqs.~\eqref{eq:fold} and \eqref{eq:ordering}, respectively.
The colors and Roman numerals distinguish Types I--IV.}
\label{fig:map}
\end{figure}

We distinguish the four regions in Fig.~\ref{fig:map} by the numbers of generation points (GPs) and annihilation points (APs) and, when both types occur, by the ordering of their auxiliary inverse temperatures relative to $\beta_m$.
The lower-slope threshold is
$\alpha_-=3-2\sqrt{2}$.
The boundary associated with the coalescence of an
interior GP--AP pair is determined by
\begin{equation}
T_m=0,\qquad T_{mm}=0.
\label{eq:fold}
\end{equation}
At this boundary, the local minimum and maximum of
$\beta(r_h)$ merge into a degenerate turning point.
The corresponding fold boundary approaches the lower
horizon-radius boundary in the limit $m\to0^+$.

Within the parameter region containing both a GP and an AP, the boundary between Types III and IV is defined by equality between the inverse temperature at the AP and the limiting inverse Hawking temperature $\beta_m=\lim_{r_h\to0^+}\beta(r_h)$. Because the AP is a local maximum of $\beta(r_h)$, we determine this boundary from
\begin{equation}
T_m=0,\qquad
\beta(r_h)=\beta_m,\qquad r_h>0,
\label{eq:ordering}
\end{equation}
with the turning-point root chosen on the AP branch. We determine the parameter-space boundaries numerically from Eqs.~\eqref{eq:fold} and \eqref{eq:ordering}.
For $Q_1/l=2$, the ordering condition gives
$\alpha\simeq0.18591245$, whereas the GP--AP pair merges
at $\alpha\simeq0.19200571$.
In the extended survey, Type I reappears for
$\alpha>3+2\sqrt2$, consistently with the change in the
small-horizon stability identified in Eq.~\eqref{eq:slope}.
This region lies outside the focused parameter range
shown in Fig.~\ref{fig:map}.
The GP and AP locations are obtained numerically
from $\partial_{r_h}\beta=0$, with
$\tau=\beta(r_h)$.

The two parameter boundaries meet in the limit
$m\to0^+$, where the conditions
$T_m=T_{mm}=0$ require
$\alpha=\alpha_-, \qquad \frac{4(Q_1+Q_2)^2}{l^2}=1+\alpha_-.$
For $Q_1\geq Q_2$, the corresponding charges are
\begin{equation}
\begin{aligned}
\frac{Q_1}{l}
&=\frac{\sqrt{1+\alpha_-}
+\sqrt{1-3\alpha_-}}{4},\\
\frac{Q_2}{l}
&=\frac{\sqrt{1+\alpha_-}
-\sqrt{1-3\alpha_-}}{4},
\end{aligned}
\label{eq:cusp}
\end{equation}
or
$(Q_1/l,Q_2/l)\simeq (0.44475340,0.09644270)$.

Figures~\ref{fig:typeI}--\ref{fig:typeIV} show four representative defect curves obtained from Eq.~\eqref{eq:defect}; Table~\ref{tab:parameters} lists their charge parameters and the auxiliary inverse temperatures of the degenerate points. All four profiles share the same limiting behavior of the inverse Hawking temperature, as derived in Eqs.~\eqref{eq:betam} and \eqref{eq:large}: the inverse Hawking temperature approaches a finite positive value as $r_h\to0^+$ and vanishes as $r_h\to\infty$. 
Red and blue curves denote locally stable and unstable branches, respectively, while black and pink markers denote GPs and APs. The insets in Figs.~\ref{fig:typeIII} and \ref{fig:typeIV} enlarge the small-radius branches.

Type I corresponds to the $W^{0-\leftrightarrow1+}$
class, while Types II and III provide two distinct
realizations of the $\overline W^{1+}$ subclass
introduced in Ref.~\cite{2025PhRvD.111f1501W}.
We analyze Type IV below as a realization of the conjectured $\overline W^{0-\leftrightarrow1+}$ subclass.
At each fixed value of $\tau$, the winding numbers
are arranged in order of increasing horizon radius,
and the arrows connecting successive winding
sequences indicate the corresponding auxiliary
inverse-temperature intervals.

\begin{table*}[t]
\caption{Representative charge parameters, limiting inverse
temperatures $\beta_m$, and auxiliary inverse temperatures
at the GPs and APs, with $l/r_0=1$. A dash denotes the
absence of the corresponding degenerate point.}
\label{tab:parameters}
\centering
\begingroup
\setlength{\tabcolsep}{8pt}
\renewcommand{\arraystretch}{1.12}
\begin{tabular}{ccccccc}
\toprule
Type & $Q_1/r_0$ & $Q_2/r_0$ & $\alpha$ &
$\beta_m/r_0$ & $\tau_{\rm GP}/r_0$ &
$\tau_{\rm AP}/r_0$\\
\midrule
I   & 2.0 & 0.0200 & 0.16 & 4.33323125 & --- & 4.51394526\\
II  & 0.6 & 0.0750 & 0.18 & 4.51818604 & --- & ---\\
III & 0.9 & 0.0500 & 0.18 & 4.51818604 & 4.51102880 & 4.51562398\\
IV  & 2.0 & 0.0225 & 0.18 & 4.51818604 & 4.51343039 & 4.55359874\\
\bottomrule
\end{tabular}
\endgroup
\end{table*}

\subsection{The case of Type I}

\begin{figure}[t]
\centering
\includegraphics[width=\linewidth]{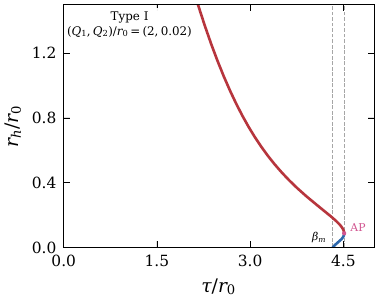}
\caption{Defect curve $\tau=\beta(r_h)$ for Type I at
$(Q_1,Q_2)/r_0=(2,0.02)$ and $l/r_0=1$.
Red and blue curves denote locally stable and unstable branches,
respectively. The pink marker identifies the AP, while the
gray vertical dashed lines indicate $\beta_m$ and $\tau_{\rm AP}$.
Here $\beta_m$ is the limiting inverse Hawking temperature
as $r_h\to0^+$.}
\label{fig:typeI}
\end{figure}

For the Type I representative listed in Table~\ref{tab:parameters},
the defect curve in Fig.~\ref{fig:typeI} approaches
$\beta_m/r_0=4.33323125$ as $r_h\to0^+$, increases to a single
interior maximum (AP) at $\tau_{\rm AP}/r_0=4.51394526$,
and subsequently decreases to zero as $r_h\to\infty$.
No GP occurs, and the numbers of generation and annihilation
points are $(N_{\rm GP},N_{\rm AP})=(0,1)$.

For $0<\tau<\beta_m$, a single zero lies on the
stable large-black hole branch, with a positive
Jacobian and winding number $w_1=W=+1$.
At $\tau=\beta_m$, the limiting zero reaches the
excluded lower horizon-radius boundary $r_h=0$,
while the finite zero on the large-black hole branch
remains in the physical domain. Since only interior
zeros contribute to the global topological number,
$W$ remains $+1$.

Beyond $\beta_m$, a zero with negative winding number
enters the physical domain through the lower
horizon-radius boundary. In the interval
$\beta_m<\tau<\tau_{\rm AP}$, the two equilibrium
states have Jacobian signs $(-,+)$, corresponding
to the winding sequence $[-,+]$ in order of
increasing horizon radius. Their contributions
give $W=0$. At the AP, the two zeros with opposite
winding numbers merge and annihilate, so that no
finite equilibrium state remains for
$\tau>\tau_{\rm AP}$.
The unstable innermost branch, stable outermost branch, finite inverse-temperature limit at the lower horizon-radius endpoint, and one AP with no GP identify this profile with the established $W^{0-\leftrightarrow1+}$ class introduced in Ref.~\cite{2025PhRvD.111f1501W}.

\subsection{The case of Type II}

\begin{figure}[t]
\centering
\includegraphics[width=\linewidth]{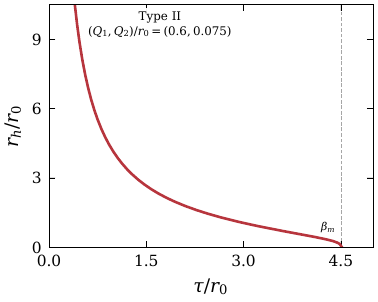}
\caption{Defect curve for Type II at
$(Q_1,Q_2)/r_0=(0.6,0.075)$ and $l/r_0=1$.
}
\label{fig:typeII}
\end{figure}

For Type II, Fig.~\ref{fig:typeII} shows a monotonically
decreasing inverse-temperature profile, ranging from
$\beta_m/r_0=4.51818604$ at the lower endpoint to zero
as $r_h\to\infty$.
Neither a GP nor an AP occurs, so
$(N_{\rm GP},N_{\rm AP})=(0,0)$.

Throughout $0<\tau<\beta_m$, the vector field has a single nondegenerate zero with positive Jacobian. A counterclockwise contour enclosing this zero gives $w_1=W=+1$, with $\Omega_1(2\pi)=2\pi$. As $\tau\to\beta_m^-$, the stable zero approaches the excluded lower boundary $r_h=0$. At \(\tau=\beta_m\), its limiting position lies on this boundary, leaving no interior equilibrium zero. No finite equilibrium state therefore exists for \(\tau\geq\beta_m\).
Both the innermost and outermost branches are locally
stable. A stable large black hole persists in the
high-temperature limit, whereas no equilibrium state
exists in the low-temperature limit.
These properties identify Type II with the established
$\overline W^{1+}$ subclass introduced in
Ref.~\cite{2025PhRvD.111f1501W}.

\subsection{The case of Type III}

\begin{figure}[t]
\centering
\includegraphics[width=\linewidth]{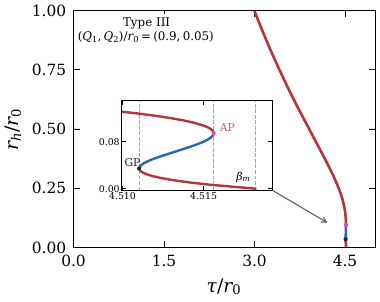}
\caption{Defect curve for Type III at
$(Q_1,Q_2)/r_0=(0.9,0.05)$ and $l/r_0=1$.
The inset resolves the GP (black)
and AP (pink), whose inverse temperatures satisfy
$\tau_{\rm GP}<\tau_{\rm AP}<\beta_m$.
}
\label{fig:typeIII}
\end{figure}

Type III, shown in Fig.~\ref{fig:typeIII}, has the same
asymptotic behavior as Type II:
$\beta_m/r_0=4.51818604$ and $\beta(\infty)=0$.
Its defect curve contains one GP and one AP.
Their auxiliary inverse temperatures are
$\tau_{\rm GP}/r_0=4.51102880,\qquad \tau_{\rm AP}/r_0=4.51562398$,
with the ordering $\tau_{\rm GP}<\tau_{\rm AP}<\beta_m.$

For $0<\tau<\tau_{\rm GP}$, the vector field has one
stable zero with positive Jacobian and winding number
$w_1=+1$.
At $\tau=\tau_{\rm GP}$, a stable--unstable pair is
generated at smaller horizon radii.

For $\tau_{\rm GP}<\tau<\tau_{\rm AP}$, three zero points are present, with Jacobian signs $(+,-,+)$ and winding sequence $[+,-,+]$. The innermost and outermost branches are locally stable, while the intermediate branch is unstable. At the AP, the intermediate and outermost zeros annihilate, leaving the stable innermost zero. The winding-number evolution is therefore $[+]\longrightarrow[+,-,+]\longrightarrow[+]$. The surviving zero has positive Jacobian and winding number $+1$, so $W=+1$ throughout the intervals $0<\tau<\beta_m$ containing finite equilibrium states.

As $\tau\to\beta_m^-$, the remaining stable zero approaches the excluded lower boundary. At $\tau=\beta_m$, it reaches this boundary, leaving no interior zero and no finite equilibrium state for $\tau\geq\beta_m$. Type III therefore provides a second realization of the $\overline W^{1+}$ subclass of Ref.~\cite{2025PhRvD.111f1501W}, with $(N_{\rm GP},N_{\rm AP})=(1,1)$. Both Types II and III satisfy the defining criteria of the $\overline W^{1+}$ subclass: $W=+1$, a finite positive lower-endpoint inverse temperature $\beta(r_m)=\beta_m$, $\beta(\infty)=0$, and locally stable innermost and outermost branches. Both also exhibit a stable large black hole in the high-temperature limit and no finite equilibrium state in the low-temperature limit~\cite{2025PhRvD.111f1501W}. Their difference lies in the internal defect-branch evolution: Type II has no interior GP or AP, whereas Type III contains one GP--AP pair. Since the pair carries zero net winding number, its generation and annihilation leave $W$ unchanged. Thus, Types II and III represent distinct defect-curve realizations of the same thermodynamic topological subclass.

\subsection{The case of Type IV}

\begin{figure}[t]
\centering
\includegraphics[width=\linewidth]{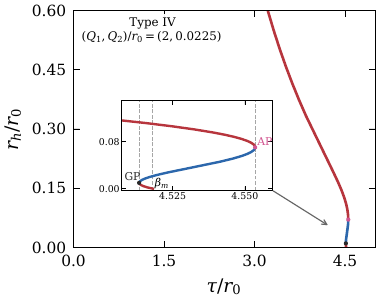}
\caption{Defect curve for Type IV at
$(Q_1,Q_2)/r_0=(2,0.0225)$ and $l/r_0=1$.
The inset resolves the GP (black), the AP (pink), and the limiting inverse Hawking temperature
$\beta_m$ as $r_h\to0^+$,
with $\tau_{\rm GP}<\beta_m<\tau_{\rm AP}$.
}
\label{fig:typeIV}
\end{figure}

Type IV, shown in Fig.~\ref{fig:typeIV}, exhibits
the same asymptotic behavior as Types II and III.
Both its innermost and outermost branches are locally
stable, and the defect curve contains one GP and one AP,
with $\tau_{\rm GP}<\beta_m<\tau_{\rm AP}$.

The corresponding winding-number sequence is
$[+]\longrightarrow[+,-,+]\longrightarrow[-,+]$.
For $\tau_{\rm GP}<\tau<\beta_m$, three equilibrium
states coexist. As the auxiliary inverse temperature
reaches $\beta_m$, the stable innermost zero arrives
at the excluded lower boundary $r_h=0$ and leaves
the physical domain. The unstable small and stable
large black hole zeros remain, giving the winding
sequence $[-,+]$ and the global topological number
$W=0$.
The remaining pair of opposite-winding zeros
coalesces and annihilates at the AP. Consequently,
no finite equilibrium state survives for
$\tau>\tau_{\rm AP}$.
The locally stable innermost and outermost branches, together with the finite inverse-temperature limit at the lower horizon-radius endpoint and the winding-number sequences,
identify Type IV as a realization of the
$\overline W^{0-\leftrightarrow1+}$ subclass
conjectured in Ref.~\cite{2026arXiv261036796L}.

Types III and IV differ in the ordering of the AP and the lower-boundary crossing. In Type III, the AP occurs first, after which the remaining positive-winding zero approaches the lower boundary. In Type IV, the positive-winding innermost zero reaches the boundary before the AP, leaving two interior zeros with opposite winding numbers. Thus, although the two types share the same inverse-temperature asymptotics and intermediate winding sequence $[+,-,+]$, their subsequent sequences differ: $[+]$ for Type III and $[-,+]$ for Type IV. In Type IV, the global topological number changes from $W=+1$ to $W=0$ while finite black hole equilibrium states remain on both sides of the boundary crossing.

Table~\ref{tab:types} summarizes the thermodynamic topological properties of the four profiles. Along the defect curves, $\tau=\beta=1/T$, so $\tau\to0^+$ and $\tau\to\infty$ correspond to the high- and low-temperature limits, respectively. All four profiles contain a stable large black hole in the high-temperature limit, whereas no finite equilibrium state exists in the low-temperature limit. The winding sequences refer to open inverse-temperature intervals containing finite equilibrium zeros.

\begin{table*}[t]
\caption{Thermodynamic topological properties of the
four representative profiles.
The innermost and outermost entries refer to the
corresponding branches of the full defect curve.
The low- and high-temperature limits are evaluated
along the defect curve, where $\tau=\beta=1/T$.}
\label{tab:types}
\centering
\small
\setlength{\tabcolsep}{4pt}
\renewcommand{\arraystretch}{1.12}
\begin{tabular}{ccccccccc}
\toprule
Type & (Sub)class & Innermost & Outermost
& \shortstack{Low $T$\\($\beta\to\infty$)}
& \shortstack{High $T$\\($\beta\to0$)}
& DPs $(N_{\rm GP},N_{\rm AP})$
& Winding sequences & $W$\\
\midrule
I & $W^{0-\leftrightarrow1+}$
& Unstable & Stable
& No & Stable large
& $(0,1)$ & $[+]\to[-,+]$ & $+1\to0$\\

II & $\overline W^{1+}$
& Stable & Stable
& No & Stable large
& $(0,0)$ & $[+]$ & $+1$\\

III & $\overline W^{1+}$
& Stable & Stable
& No  & Stable large
& $(1,1)$ & $[+]\to[+,-,+]\to[+]$ & $+1$\\

IV & $\overline W^{0-\leftrightarrow1+}$
& Stable & Stable
& No & Stable large
& $(1,1)$ & $[+]\to[+,-,+]\to[-,+]$ & $+1\to0$\\
\bottomrule
\end{tabular}
\end{table*}

The representative solutions for Types II--IV in Table I have the same charge product, $\alpha=4Q_1Q_2/l^2=0.18$, and therefore share the same asymptotic behavior of inverse temperature $\beta_m$ at the lower horizon-radius endpoint. At fixed $\alpha=0.18$, a GP--AP pair first appears at $Q_1/l\simeq0.78522201$. With increasing charge asymmetry, the AP reaches $\beta_m$ at $Q_1/l\simeq0.94143116$, changing the branch evolution from Type III to Type IV. Charge asymmetry therefore distinguishes thermodynamic topological subclasses within the same fixed-charge ensemble, even when the lower- and large-horizon inverse-temperature limits coincide.

\subsection{Other charge configurations}
\label{sec:othercharges}

To study the two-charge results in the broader four-dimensional STU--AdS family, we also examine representative neutral, single-charge, and multi-charge configurations, including the charge sectors studied by Wu et al.~\cite{2024JHEP...06..213W}. We consider all configurations at fixed physical electric charges and pressure. Their inverse-temperature limits and thermodynamic topological classifications are summarized in Table~\ref{tab:othercharges}, and the representative charge configurations used in the numerical analysis are listed in Table~\ref{tab:otherchargeparameters} for $l/r_0=1$.

For the neutral and single-charge solutions, the inverse
Hawking temperature vanishes at both the lower and
large-horizon limits, corresponding to the established
$W^{0-}$ class.
For three or four nonzero charges, the inverse
temperature diverges at the minimal horizon radius
and vanishes as $r_h\to\infty$.
For three nonzero charges, the lower endpoint is
$r_m=0$, where the horizon area vanishes and
$T\to0$.
For four nonzero charges, the lower endpoint is the
finite extremal radius $r_m=r_{\rm ext}>0$, where
$T\to0$ as well.
The parameter ranges examined contain both monotonic defect curves and profiles with a GP--AP pair. Their winding sequences are $[+]$ and $[+,-,+]$, respectively, and both are consistent with the established $W^{1+}$ class \cite{2024PhRvD.110h1501W}. These single- and three-branch structures are also consistent with the canonical thermodynamic behavior studied in Ref.~\cite{2015JHEP...09..184C}.

For the two-charge configurations with equal physical
charges considered here, the canonical temperature
exhibits either monotonic behavior or a single minimum.
The corresponding inverse-temperature profile is
monotonic or develops a single maximum (AP).
No GP--AP pair occurs in this sector, and the resulting
defect curves exhibit Type-II-like or Type-I-like
profiles.

Among the representative configurations examined,
a GP--AP pair coexisting with a finite positive
lower-endpoint inverse-temperature limit is found
only in the unequal two-charge sector. The Type IV realization additionally requires $\tau_{\rm GP}<\beta_m<\tau_{\rm AP}$. The unequal two-charge sector therefore provides the setting for the thermodynamic topological subclass investigated here.

\begin{table}[t]
\caption{Representative charge configurations of
four-dimensional STU--AdS black holes at fixed physical
charges and pressure.
In all cases, $\beta(\infty)=0$.
``Finite'' denotes a positive finite limiting inverse
temperature; the unequal two-charge entries refer to the
representative profiles defined above.}
\label{tab:othercharges}
\centering
\begin{tabular}{@{}lcl@{}}
\toprule
Charge configuration & $\beta(r_m)$ & Class or profile\\
\midrule
Neutral or one charge & $0$ & $W^{0-}$\\
Two equal charges & Finite & Type-I-like, Type-II-like\\
Two unequal charges & Finite & Types I--IV\\
Three or four charges & $\infty$ & $W^{1+}$\\
\bottomrule
\end{tabular}
\end{table}

\begin{table}[t]
\caption{Representative fixed-charge configurations
used in the numerical analysis, with $l/r_0=1$.}
\label{tab:otherchargeparameters}
\centering
\begin{tabular}{@{}lcc@{}}
\toprule
Configuration &
$(Q_1,Q_2,Q_3,Q_4)/r_0$ &
Profile \\
\midrule
Neutral
& $(0,0,0,0)$
& One AP \\

Single charge
& $(0.1,0,0,0)$
& One AP \\

Two equal charges
& $(0.1,0.1,0,0)$
& Type-I-like \\

Two equal charges
& $(0.5,0.5,0,0)$
& Type-II-like \\

Three charges
& $(0.02,0.02,0.02,0)$
& GP--AP \\

Three charges
& $(0.4,0.4,0.4,0)$
& Monotonic \\

Four charges
& $(0.02,0.02,0.02,0.02)$
& GP--AP \\

Four charges
& $(0.4,0.4,0.4,0.4)$
& Monotonic \\
\bottomrule
\end{tabular}
\end{table}

\section{Winding numbers and topological phase transition}
\label{sec:realization}

\subsection{Vector fields and winding numbers}

\begin{table*}[t]
\caption{Zero-point locations, contour amplitudes, and residues
of the Type IV representative at three selected values
of the auxiliary inverse temperature.}
\label{tab:zeros}
\centering
\begingroup
\setlength{\tabcolsep}{6pt}
\renewcommand{\arraystretch}{1.12}
\begin{tabular}{ccccccc}
\toprule
Configuration & $\tau/r_0$ & $r_{h,i}/r_0$ & $\epsilon_{r,i}$ & $\epsilon_{\Theta,i}$ &
$\operatorname{Res}_{r_{h,i}}\mathcal R$ & $w_i$\\
\midrule
$A$ & 3.61074 & 0.42090 & 0.04209 & 0.42 & $+0.39241$ & $+1$\\
\midrule
$B$ & 4.51581 & 0.00277 & 0.00055 & 0.65 & $+1.42752$ & $+1$\\
    &         & 0.01782 & 0.00301 & 0.52 & $-1.78737$ & $-1$\\
    &         & 0.11144 & 0.01872 & 0.65 & $+0.57168$ & $+1$\\
\midrule
$C$ & 4.53589 & 0.04002 & 0.01601 & 0.42 & $-0.99796$ & $-1$\\
    &         & 0.09809 & 0.02323 & 0.42 & $+0.80282$ & $+1$\\
\bottomrule
\end{tabular}
\endgroup
\end{table*}

\begin{figure*}[t]
\centering
\includegraphics[width=\linewidth]{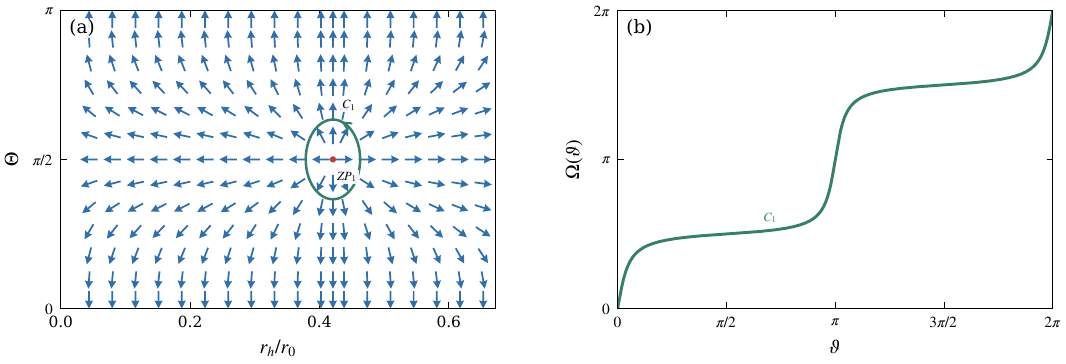}
\caption{Thermodynamic vector field and accumulated
deflection angle at $\tau_A/r_0=3.61074$ for the parameters listed in Table~\ref{tab:parameters}.
(a) The normalized vector field
$\boldsymbol n=\boldsymbol\phi/|\boldsymbol\phi|$
and the closed contour $C_1$ enclosing the stable zero
$ZP_1$. The arrows at $\Theta=0,\pi$ represent the
one-sided boundary limits of $\boldsymbol n$.
(b) The accumulated deflection along $C_1$,
with $\Omega_1(2\pi)=2\pi$ and $w_1=W=+1$.
The contour parameters are listed in Table~\ref{tab:zeros}.}
\label{fig:one}
\end{figure*}

\begin{figure*}[t]
\centering
\includegraphics[width=\linewidth]{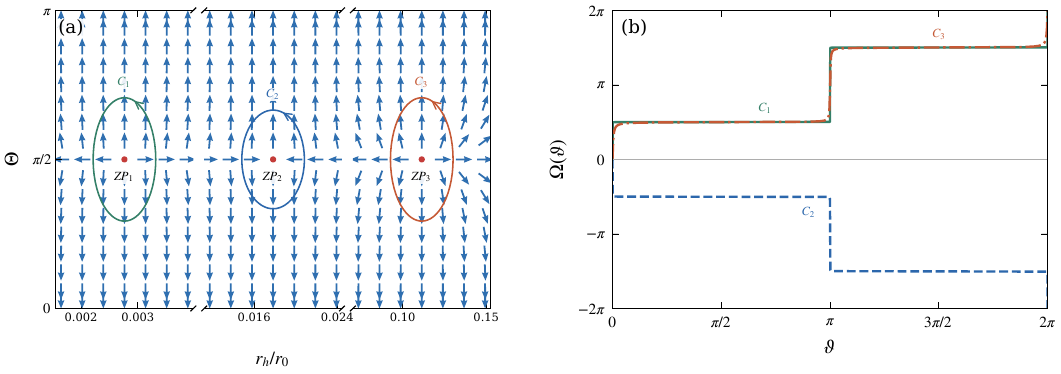}
\caption{Thermodynamic vector field and accumulated
deflection angles at $\tau_B/r_0=4.51581$.
(a) The three zero points $ZP_1,ZP_2,ZP_3$ are enclosed
by $C_1,C_2,C_3$, respectively.
The radial axis is broken for display; all zero locations
and contours are evaluated in the original $r_h$ coordinate.
(b) The accumulated deflections after one circuit of
the corresponding contours are
$(2\pi,-2\pi,2\pi)$, giving winding numbers
$(+1,-1,+1)$ and $W=+1$.
}
\label{fig:three}
\end{figure*}

Figures~\ref{fig:one}, \ref{fig:three}, and \ref{fig:two} show the vector-field configurations and accumulated deflection angles at three representative auxiliary inverse temperatures. For the Type IV representative in Table~\ref{tab:parameters}, we locate the GP and AP by solving $T_m=0$ along the fixed-physical-charge family and imposing $\tau=\beta(r_h)$. Their coordinates are
$(\tau_{\rm GP}/r_0,r_{h,\rm GP}/r_0)
=(4.51343039,0.00987484)$ and
$(\tau_{\rm AP}/r_0,r_{h,\rm AP}/r_0)
=(4.55359874,0.07019854)$, respectively, with $\beta_m/r_0=4.51818604$.

At $\tau_A<\tau_{\rm GP}$, Fig.~\ref{fig:one}
contains one stable large-black hole zero.
After one counterclockwise circuit of $C_1$, the
accumulated deflection is $2\pi$, giving
$w_1=W=+1$.

For $\tau_{\rm GP}<\tau_B<\beta_m$, Fig.~\ref{fig:three} contains three zero points with winding sequence $[+,-,+]$. The innermost and outermost states are locally stable, while the intermediate state is unstable. The accumulated deflections along $C_1,C_2,C_3$ are $(2\pi,-2\pi,2\pi)$, giving $W=+1$.

\subsection{Thermodynamic topological phase transition}
\label{sec:transition}

\begin{figure*}[t]
\centering
\includegraphics[width=\linewidth]{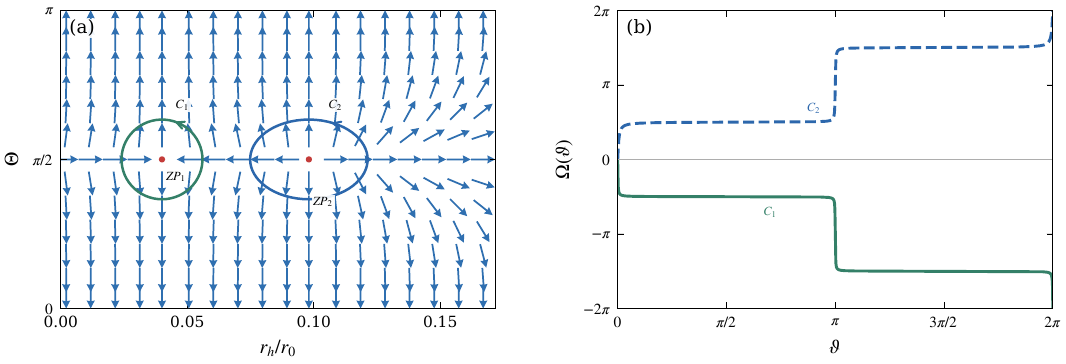}
\caption{Thermodynamic vector field and accumulated
deflection angles at $\tau_C/r_0=4.53589$.
(a) The remaining unstable small and stable large
black hole zeros, enclosed by $C_1$ and $C_2$.
(b) Their accumulated deflections are $-2\pi$ and
$2\pi$, respectively, giving winding numbers $-1$
and $+1$ and a total topological number $W=0$.
}
\label{fig:two}
\end{figure*}

As $\tau$ approaches $\beta_m$ from below, the stable
small-black hole zero in Fig.~\ref{fig:three} approaches
the lower boundary $r_h\to0^+$.
For $\beta_m<\tau_C<\tau_{\rm AP}$, this zero is
absent from the physical domain, while the remaining
unstable and stable zeros have winding numbers $[-,+]$,
as shown in Fig.~\ref{fig:two}.
Their accumulated deflections are $-2\pi$ and $2\pi$,
respectively, giving $W=0$, in agreement with
Eqs.~\eqref{eq:degree} and \eqref{eq:residue-w}.

Near the lower horizon boundary, Eq.~\eqref{eq:slope} gives $\beta_{r_h}(0^+)<0$ for Type IV.
Defining
$\kappa_m=-\beta_{r_h}(0^+)>0,$
the inverse-temperature profile has the expansion
\begin{equation}
\begin{aligned}
\beta(r_h)
&=\beta_m-\kappa_m r_h+O(r_h^2),\\
r_{h,\mathrm{small}}
&=\frac{\beta_m-\tau}{\kappa_m}
+O\!\left((\beta_m-\tau)^2\right).
\end{aligned}
\label{eq:boundary-crossing}
\end{equation}
For $\tau<\beta_m$, the positive-winding zero lies near the lower boundary and reaches it as $\tau\to\beta_m^-$. Because $r_h=0$ is excluded from the physical domain of black hole equilibrium states, this zero leaves the domain for $\tau>\beta_m$. At $\tau=\beta_m$, the two interior zeros have winding sequence $[-,+]$ and give $W=0$; the limiting boundary zero is excluded from the sum.

As $\tau$ increases through $\beta_m$, no zero enters the physical domain, while one zero with $w=+1$ leaves it. Thus,
$\sum_{\mathrm{entering}}w_i=0,\qquad
\sum_{\mathrm{leaving}}w_i=+1,$
and the global topological number changes by
$\Delta W=
\sum_{\mathrm{entering}}w_i
-\sum_{\mathrm{leaving}}w_i=-1$.
Type I exhibits a different boundary-crossing behavior: its innermost branch is unstable, and a zero with $w=-1$ enters the physical domain as $\tau$ passes through $\beta_m$. This gives the same change, $\Delta W=-1$, through the entry of a negative-winding zero rather than the exit of a positive-winding zero. In both cases, the change in $W$ is determined by the nonzero winding number carried by the zero crossing the physical boundary.

Temperature-dependent thermodynamic topological
phase transitions were identified for charged AdS
black holes in gauged supergravity by Wu \textit{et} al.~
\cite{2024JHEP...06..213W} and incorporated into
the $W^{0-\leftrightarrow1+}$ class in
Ref.~\cite{2025PhRvD.111f1501W}.
Their subsequent analysis distinguishes a change
in $W$ caused by a zero crossing the physical boundary
from a finite-radius turning point at which
opposite-winding branches annihilate
\cite{2026arXiv260707364W}.
The same distinction is realized here in the
canonical ensemble at fixed physical electric charges.

\section{Discussion}
\label{sec:discussion}

The STU--AdS results show that identifying a thermodynamic topological subclass requires both the asymptotic behavior of the inverse Hawking temperature and the evolution of equilibrium branches. The original classification is based on the global topological number~\cite{2022PhRvL.129s1101W}; subsequent developments incorporate inverse-temperature asymptotics and the local stability of the innermost and outermost branches~\cite{2024PhRvD.110h1501W,2025PhLB..86039163Z}. Types II--IV have the same charge product at fixed pressure and therefore share the lower-endpoint inverse temperature $\beta_m=\lim_{r_h\to0^+}\beta(r_h)$; all three profiles satisfy $\beta(r_h)\to0$ as $r_h\to\infty$. Increasing the charge asymmetry at fixed charge product and pressure produces a GP--AP pair and moves the AP from below to above $\beta_m$. Types II and III consequently belong to the $\overline W^{1+}$ subclass, whereas Type IV realizes the conjectured $\overline W^{0-\leftrightarrow1+}$ subclass. Although Types III and IV share the intermediate winding sequence $[+,-,+]$, the AP and lower-boundary crossing occur in a different order. Neither the endpoint asymptotics nor the winding sequence at a single value of $\tau$ is sufficient on its own to distinguish these subclasses.

Recent studies have explored the correspondence between the geometric classification based on the extrema of the Hawking temperature, the thermodynamic-topological classification, and their complex-analytic description in terms of Riemann-surface foliations~\cite{2026EPJC...86..642Z,2026PhLB..88040822Z}.
Types III and IV each exhibit two nondegenerate extrema of $T(r_h)$.
This extremum-count criterion captures their common turning-point structure, but does not by itself encode the relative ordering of the annihilation point and the crossing of the physical lower boundary at $\tau=\beta_m$. Specifically, the two events satisfy $\tau_{\rm GP}<\tau_{\rm AP}<\beta_m$ for Type III, whereas $\tau_{\rm GP}<\beta_m<\tau_{\rm AP}$ for Type IV. Their distinction at the thermodynamic-topological level is thus determined by the endpoint behavior together with the evolution of the defect branches, rather than by the number of extrema alone.

The fixed-\((Q_1,Q_2,P)\) path adopted here differs from the fixed-solution-parameter path considered by Wu \textit{et al.}~\cite{2024JHEP...06..213W,2025PhRvD.111f1501W}. This distinction reflects the dependence of the topological degree associated with the thermodynamic vector field on the thermodynamic potential, fixed reservoir intensities, and admissible state space~\cite{2026NuPhB1030.7597L}.

The dyonic AdS black holes exhibit
configurations with one, three, or five equilibrium
zeros while retaining $W=+1$
\cite{2024EPJC...84.1294C}.
The additional zeros occur in opposite-winding pairs.
In contrast, the present STU--AdS family admits a
boundary-induced change in $W$ when a zero point with
nonzero winding number crosses the physical lower
boundary.

The causal magnetic black hole family in nonlinear electrodynamics provides a complementary boundary-crossing mechanism~\cite{2026arXiv261036796L}. It realizes the $\overline W^{0+\leftrightarrow1-}$ subclass, with a finite positive inverse-temperature limit at the minimal horizon radius and a divergent limit as $r_h\to\infty$. Its winding sequence $[+,-]\to[-,+,-]\to[-]$ includes the entry of an unstable small-black hole zero through the physical lower boundary, changing $W$ from $0$ to $-1$. By contrast, Type IV of the present STU--AdS family exhibits the complementary, mirror-like behavior: its innermost and outermost branches are stable, $\beta(\infty)=0$, and its winding sequence evolves as $[+]\to[+,-,+]\to[-,+]$. A stable small-black hole zero leaves the physical domain, changing $W$ from $+1$ to $0$. The two systems therefore exhibit the same change, $\Delta W=-1$, as $\tau$ increases, through distinct boundary-crossing mechanisms and with different inverse-temperature asymptotics and branch structures.

Previous studies have shown that rotation, spacetime
dimension, charge configurations, and scalar couplings
can give rise to distinct thermodynamic topological
classes and subclasses
\cite{2023PhRvD.107b4024W,2023PhRvD.107h4002W,
2024PhLB..85638919Z,2026EPJC...86..187W,
2026EPJC...86...78B,2025PhRvD.112l4024A}.
The present results identify charge asymmetry at fixed
physical charge product and pressure as an additional
factor governing equilibrium-branch evolution in
two-charge STU--AdS black holes.

More broadly, the symmetry properties of inverse-temperature profiles may provide a useful heuristic for anticipating further thermodynamic topological subclasses. By examining complementary $(r_h,\beta)$ profiles, Wu \textit{et al.} conjectured the possible $W^{0+\leftrightarrow1-}$ class and the $\overline W^{1-}$ and $\widehat W^{1-}$ subclasses as counterparts of structures identified in their classification~\cite{2025PhRvD.111f1501W}. Subsequent studies have provided physical realizations of $W^{0+\leftrightarrow1-}$ and $\overline W^{1-}$ in causal magnetic nonlinear electrodynamics, while $\overline W^{1-}$ has also been realized in magnetic GMGHS black holes~\cite{2026arXiv261036796L,Yin:2026fig}. 
By contrast, an explicit physical realization of the $\widehat W^{1-}$ candidate proposed by Wu \textit{et al.} has not yet been established. A related symmetry-based conjecture was also proposed in Ho\v{r}ava--Lifshitz gravity, where $\ddot W^{1+}$ was suggested as a possible counterpart of the identified $\ddot W^{1-}$ subclass; its physical realization remains to be demonstrated~\cite{2025EPJC...85.1386C}.
Furthermore, the charged McGuigan--Nappi--Yost black hole
realizes the $\breve W^{1+}$ subclass, characterized by
a divergent inverse temperature at the minimal horizon
radius and a finite, nonzero large-horizon limit, with
a single stable branch of positive winding. Its
complementary $\breve W^{1-}$ subclass, characterized
by a vanishing inverse temperature at the lower endpoint
and a finite, nonzero large-horizon limit, was also
conjectured, with negative winding; its physical
realization remains to be established
~\cite{2026arXiv261041585Y}.
Taken together, these developments suggest that profile symmetry can guide the identification of candidate thermodynamic topological subclasses, while the present Type IV solution provides an explicit physical realization of one such prediction. 
Further studies across different gravitational theories, spacetime dimensions, matter sectors, and thermodynamic ensembles may test the scope of this symmetry-guided approach and determine whether the remaining candidates admit physically consistent realizations.

Beyond identifying additional thermodynamic topological subclasses, an important question is how different topological manifestations reflect the underlying equilibrium structure. Recent work has interpreted different auxiliary-inverse-temperature slices as selecting distinct equilibrium states from a common fixed-charge equilibrium curve~\cite{2026arXiv260707364W}. For the representative EMDA, Horowitz--Sen, and Kaluza--Klein black holes studied therein, a negative-winding zero enters through the physical lower boundary as $\tau$ increases, changing $W$ from $+1$ to $0$, whereas subsequent interior pairwise annihilation changes the number of equilibrium states without affecting $W$. Thus, boundary crossing changes the global topological number, while interior pairwise generation and annihilation preserve it.
Both mechanisms occur in the present STU--AdS family, but their ordering and boundary-crossing direction depend on charge asymmetry. Type I exhibits the same boundary-entry mechanism as the examples in Ref.~\cite{2026arXiv260707364W}, whereas Type II involves the exit of a stable positive-winding zero without interior generation or annihilation. In Type III, the GP--AP pair is generated and subsequently annihilated before the innermost stable zero exits through the lower boundary, yielding $1\to3\to1\to0$. In Type IV, the stable innermost zero exits between the GP and AP, leaving an unstable--stable pair that subsequently annihilates, yielding $1\to3\to2\to0$. These results show that charge asymmetry controls the ordering of interior and boundary events. In particular, Types III and IV demonstrate that distinct thermodynamic topological subclasses can share the same endpoint asymptotics and intermediate winding sequence $[+,-,+]$ while exhibiting different equilibrium-branch evolution.
Whereas Ref.~\cite{2026arXiv260707364W} relates different thermodynamic topological manifestations to different temperature slices of a common fixed-charge equilibrium structure, the present results complement this perspective by showing how charge asymmetry can reorganize the defect-branch structure and the ordering of boundary crossings and interior GP/AP events. The additional structures identified here therefore not only enrich the thermodynamic topological classification but also provide further examples for understanding the physical mechanisms underlying distinct topological manifestations.

\section{Conclusions}
\label{sec:conclusions}

We have characterized the thermodynamic topological
structure of four-dimensional two-charge STU--AdS
black holes in the canonical ensemble at fixed
physical charges and pressure.
The inverse Hawking temperature approaches a finite
positive limit as $r_h\to0^+$ and vanishes as
$r_h\to\infty$.
The parameter-space survey identifies four
representative defect-curve profiles.
They realize the established $W^{0-\leftrightarrow1+}$
class, two realizations of the established $\overline W^{1+}$
subclass, and the recently conjectured $\overline W^{0-\leftrightarrow1+}$ subclass.
The defect curve of Type IV is characterized by locally stable
innermost and outermost branches and a single GP--AP
pair.
As $\tau$ increases through $\beta_m$, the stable innermost zero reaches the excluded lower horizon-radius boundary $r_h=0$ and leaves the physical domain. This boundary crossing constitutes a boundary-induced thermodynamic topological phase transition, in which the winding sequence changes from $[+,-,+]$ to $[-,+]$ and the global topological number changes from $W=+1$ to $W=0$, while a finite-radius unstable--stable pair remains. Unlike the interior GP and AP events, which generate and annihilate pairs of opposite winding numbers without changing $W$, this boundary crossing changes the global topological number. The remaining pair subsequently annihilates at the AP, above which no finite equilibrium state exists.
The deflection-angle and residue methods give the
same winding numbers at all nondegenerate equilibrium
states considered here.

At fixed $Q_1Q_2$ and pressure $P$, varying the charge ratio $Q_1/Q_2$ leaves the inverse-temperature limits $\beta(r_h\to0^+)=\beta_m$ and $\beta(r_h\to\infty)=0$ unchanged, while controlling the occurrence of a GP--AP pair and, when the pair exists, the ordering of $\tau_{\rm GP}$ and $\tau_{\rm AP}$ relative to $\beta_m$. Types III and IV therefore belong to different thermodynamic topological subclasses despite sharing the intermediate winding sequence $[+,-,+]$. These results demonstrate that the global topological number alone does not uniquely determine the thermodynamic topological subclass. Classification also requires the endpoint behavior, ordered winding sequences, and evolution of the physical black hole branches. Our findings extend the known physical realizations of thermodynamic topological subclasses and show how charge asymmetry governs equilibrium-branch evolution and boundary-induced thermodynamic topological phase transitions in four-dimensional two-charge STU--AdS black holes.
Our results further demonstrate how charge asymmetry
controls the relative ordering of interior pairwise
generation and annihilation and boundary crossing,
thereby determining whether finite-radius equilibrium
states persist after a change in the global
topological number.

Further studies across different gravitational theories, spacetime dimensions, matter sectors, and thermodynamic ensembles may establish physical realizations of conjectured subclasses and uncover additional defect structures. Beyond extending the classification, such realizations would provide comparative examples for elucidating the physical mechanisms underlying thermodynamic topology, particularly how black hole parameters govern equilibrium-branch evolution and the interplay between interior defect events and boundary-induced changes in the global topological number.

\begin{acknowledgments}
This work is supported by Guizhou provincial natural science foundation project No. ZD[2026]058.
\end{acknowledgments}

\bibliography{references}
\end{document}